\documentclass[conference]{IEEEtran}
\IEEEoverridecommandlockouts
\usepackage{cite}
\usepackage{amsmath,amssymb,amsfonts}
\usepackage{algorithmic}
\usepackage{graphicx}
\usepackage{textcomp}
\usepackage{xcolor}

\usepackage{soul}
\usepackage{multirow}
\usepackage{booktabs}

\def\BibTeX{{\rm B\kern-.05em{\sc i\kern-.025em b}\kern-.08em
    T\kern-.1667em\lower.7ex\hbox{E}\kern-.125emX}}
\begin{document}

\title{
High-Performance Hardware Accelerators for \newline  Next Generation On-Board Data Processing
\thanks{This work was supported in part by the Hellenic Foundation for Research and Innovation (HFRI) and the General Secretariat for Research and Technology GSRT) http://dx.doi.org/10.13039/501100003448 under the 1st call
for H.F.R.I for the support of Post-doctoral Researchers under Grant 990, and in part by the European Union’s Horizon 2020 research and innovation programme under Grant 776151}
}

\makeatletter
\newcommand{\linebreakand}{%
  \end{@IEEEauthorhalign}
  \hfill\mbox{}\par
  \mbox{}\hfill\begin{@IEEEauthorhalign}
}
\makeatother

\author{
\IEEEauthorblockN{
Antonis~Paschalis, Panagiotis~Chatziantoniou, \\
Dimitris~Theodoropoulos, Antonis~Tsigkanos, \\
}
\IEEEauthorblockA{Dept. of Informatics and Telecommunications \\
National \& Kapodistrian University of Athens (NKUA)\\
Athens, Greece \\
paschalis@di.uoa.gr}
\and
\IEEEauthorblockN{Nektarios~Kranitis}
\IEEEauthorblockA{Dept. of Aerospace Science \& Technology \\
National \& Kapodistrian University of Athens (NKUA)\\
Psahna Evias, Greece \\
nkran@aerospace.uoa.gr}
}

\maketitle

\begin{abstract}
Hyperspectral imaging is a key remote sensing technology. The explosive growth in hyperspectral image data volume (several TBs per orbit) and instrument data rates (in the range of 20 Gbps), compete with limited available on-board storage resources and downlink bandwidth, making hyperspectral image data compression a mission critical on-board data processing task. In order to provide continuous and reliable data transfer from the on-board systems to the ground stations, channel coding is being applied at the end of the data processing pipeline to guarantee reliable communications even at low signal-to-noise ratio regimes. Moreover, erasure correcting codes working on information packets rather than bits or symbols, can provide downlink reliability in future RF and optical links especially when Automatic Repeat Queuing (ARQ) strategies are either problematic or impossible due to specific service delay constraints and intermittent connectivity. Committed to the vision for “Space Technology Designed in Greece”, in this special session paper, we provide an overview of cutting-edge technology high-performance hardware accelerators developed in the NKUA Digital Systems and Computer Architecture Laboratory (DSCAL), applicable to next-generation payloads for earth observation, optical/RF communication and connectivity, including CCSDS hyperspectral image compression and channel-coding at bit-level and packet-level. 
\end{abstract}


\section{Introduction}

Nowadays, hyperspectral imaging is a key remote sensing technology used in Earth Observation missions for commercial, scientific and defense/security applications. The explosive growth in hyperspectral image data volume and next-generation instrument data rates (in the range of 20 Gbps), compete with limited available on-board storage resources and downlink bandwidth, making hyperspectral and multispectral image data compression a mission critical task. 
Near-lossless compression, is a quality controlled method where the absolute maximum error between each pixel of the original and reconstructed image is bounded by some user-defined value, usually less than the sensor noise. The Consultative Committee for Space Data Systems (CCSDS) recently released the CCSDS-123.0-B-2, “Low-Complexity Lossless and Near-Lossless Multispectral and Hyperspectral Image Compression” recommended standard~\cite{ccsds123_b2_blue_book}. The new issue improves on its CCSDS-123.0-B-1 lossless predecessor~\cite{ccsds123_b1_blue_book}, by providing near-lossless compression capability with user-defined absolute and/or relative error limits using an internal, closed-loop quantizer and, as well as, by introducing a Hybrid Entropy Coder option, capable of reaching sub 1 bit-per-pixel compression. The internal closed-loop quantizer of near-lossless prediction option introduced in CCSDS-123.0-B-2 introduces data dependencies, being the data-rate performance bottleneck for the near-lossless option. On the other hand, Hybrid Entropy Coder is an already-proven design, being capable to provide 1 sample-per-cycle and achieves throughput at 305 MSamples/s (4.88 Gbps) as introduced in~\cite{chatziantoniou_taes_2022}.

The first implementation of CCSDS-123.0-B-2 was based on HLS and achieved 18 MSamples/s @125MHz targeting XCKU040 FPGA \cite{Barrios2021}. Recently, a VHDL implementation of CCSDS-123.0-B-2 in \cite{Bascones2022} achieved 4.0 Gbps @ 250MHz targeting XQRKU060 FPGA, but with a significant footprint in BRAM resources (about 40\% for an AVIRIS-NG configuration) due to an extensive pixel reordering scheme that requires to allocate $N_z^2$ (spectral dimension) to eliminate the data dependencies. This significant BRAM footprint limits the applicability of segment-level parallelism that can be exploited to achieve very-high data-rate, on-board payload hyperspectral image compression on hundreds of spectral bands, as required for several next generation space missions.

The contribution introduced in this paper regarding near-lossless compression is twofold. First, we introduce a hardware architecture and implementation of near-lossless compression based on CCSDS-123.0-B-2 that eliminates the internal quantizer performance bottleneck, while preserving near-lossless functionality, fully compliant to CCSDS-123.0-B-2. Secondly, we also introduce a parallel architecture, performing segmentation by partitioning a larger image along the x-axis of the spectral cube, in order to provide very high data-rate performance in the range of several Gbps, as required by several next-generation space missions. 
A single compression engine achieves a constant throughput performance of 285 MSamples/s (4.56 Gbps) while the use of five parallel compression engines, according to the introduced architecture,  achieves 1.375 GSamples/s (22.0 Gbps) on a Xilinx KCU105 development board hosting a Xilinx Kintex Ultrascale XCKU040 FPGA. Scalability is only limited by available FPGA resources and the high-speed serial interface technology. 
To the best of our knowledge, this is the highest, scalable data-rate performance of near-lossless compression functionality based on CCSDS-123.0-B-2 algorithm implemented in FPGA technology, targeting a space-grade platform for future ESA missions and next-generation payloads.

In order to provide continuous and reliable data transfer from the on-board systems to the ground stations, channel coding is being applied at the end of the data processing pipeline to guarantee reliable communications even at low signal-to-noise ratio regimes. Low-density parity-check (LDPC) codes are linear block codes, characterized by large block lengths and sparse parity-check matrices. Among the entire range of modern error correcting codes (ECC), they have established themselves as the optimal choice for forward error correction (FEC) in modern applications. CCSDS has standardized a number of QC-LDPC code families for space communication protocols for use in RF telemetry \cite{CCSDS1310b3} and telecommand \cite{CCSDS2310b3} signaling, as well as Optical On-Off Keying (O3K) telemetry and High Photon Efficiency (HPE) beacon signalling\cite{CCSDS142}. In \cite{Theodoropoulos2020}, we have introduced optimised encoder architectures for these LDPC codes. The architectures have been implemented in space-grade and COTS FPGA platforms as hardware accelerators achieving throughput of 12 Gbps with 5 times less hardware than NASA JPL implementation.\par
The error correcting capability of bit-level channel coding, however, is limited in high speed and deep fading scenarios, such as those encountered in modern earth-to-satellite and satellite-to-satellite laser links. Moreover, these environments are characterized by high latency and traditional Automatic Repeat Queuing (ARQ) schemes are not applicable or practical, or the communication channel fading effect is so deep that bit-level channel codes cannot provide the required reliability. To address these issues, CCSDS issued in the experimental specification CCSDS-131.5-O-1\cite{CCSDS1315}, the use of packet-level LDPC erasure codes. For these codes, the encoded symbols are entire blocks of information bits. The integration of packet-level LDPC codes in the CCSDS protocol suite, and their performance evaluation is described in \cite{Alessi2020}.
Our work in \cite{Theodoropoulos2022} has been the first implementation of architectures for packet-level erasure coding schemes for high data rate satellite communications of the CCSDS experimental specification. Both the channel code encoders in \cite{Theodoropoulos2020}, as well as the packet-level encoder in \cite{Theodoropoulos2022}, feature AXI4-Stream compliant interfaces for easier integration with the hyperspectral image compressor encoders, as part of an on-board data processing chain.\par
This special session paper is organized as follows: Section II outlines the cutting-edge technology high-performance hardware accelerator developed in DSCAL for prediction-based near-lossless hyperspectral image compression based on CCSDS-123.0-B-2. Section III highlights the cutting-edge technology high-performance hardware accelerators developed in DSCAL for channel-coding at bit level and packet-level, based on CCSDS-131.0-B-3 and CCSDS-131.5-O-1, respectively, while Section IV concludes the paper.

\section{Hyperspectral Image compression}
\subsection{CCSDS-123.0-B-2}



\begin{table*}[ht]
\centering
\caption{Implementation statistics on the XCKU040 for CCSDS123.0-B-2 parallel design for AVIRIS and AVIRIS-NG images}
     \begin{tabular}{p{0.13\linewidth} p{0.16\linewidth} p{0.16\linewidth} | p{0.16\linewidth} p{0.16\linewidth}}
            \toprule
            \multirow{2}{*}{\textbf{Instrument}} & \multicolumn{2}{c|}{AVIRIS} & \multicolumn{2}{c}{AVIRIS-NG} \\
             & \multicolumn{2}{c|}{680x512x224, 16bpppb} & \multicolumn{2}{c}{640x512x432, 16bpppb} \\
            \midrule
            \textbf{Cores} & \multicolumn{1}{c}{1 core} & \multicolumn{1}{c|}{5 cores} & \multicolumn{1}{c}{1 core} & \multicolumn{1}{c}{5 cores} \\
            \midrule
            \multirow{4}{*}{\textbf{Device Resources}}
             &  18861 (7.78\%) LUTs & 67362 (27.79\%) LUTs & 19204 (7.92\%) LUTs & 68116 (28.10\%) LUTs\\
             &  21395 (4.41\%) FFs & 68987 (14.23\%) FFs & 22180 (4.58\%) FFs & 70967 (14.64 \%) FFs\\
             &  23 (1.2\%) DSPs & 115 (5.99\%) DSPs & 23 (1.2\%) DSPs & 115 (5.99\%) DSPs \\
             &  104 (17.33\%) BRAMs & 306 (51.00\%) BRAMs & 168 (28.00\%) BRAMs & 548 (91.33\%) BRAMs \\
            \midrule
            \textbf{Frequency} & 285 MHz & 275 MHz & 285 MHz & 270 MHz  \\
            \midrule
            \textbf{Power Est.} & 1.100 W & 4.221 W & 2.014 W & 5.020  W  \\
            \midrule
            \textbf{MSamples/s} & 285 & 1375 & 285 & 1350 \\
            \midrule
            \textbf{Gbps @16bpppb} & 4.56 & 22.0 & 4.56 & 21.6 \\
            \bottomrule
     \end{tabular}
\label{tab:ccsds123b2_resources}
\end{table*}

\begin{figure}[t]
    \centering
    \includegraphics[width=0.95\linewidth]{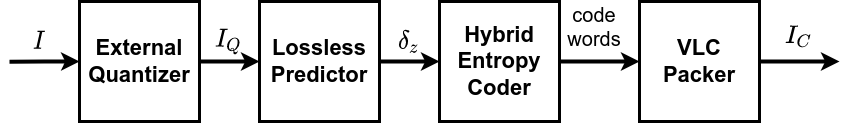}
    \caption{Top-level block diagram of the near-lossless Hyperspectral Compression Engine (HCE) based on CCSDS-123.0-B-2}
    \label{fig:ccsds123b2_hce_top}
\end{figure}

The CCSDS-123.0-B-2 standard describes a prediction-based algorithm capable of both lossless and near-lossless compression. In this paper, we introduce an architecture of near-lossless compression based on CCSDS-123.0-B-2 that eliminates the internal closed-loop quantizer performance bottleneck, while preserving near-lossless functionality, fully compliant to CCSDS-123.0-B-2. This is achieved by employing, external, hardware-friendly quantization, operating the CCSDS-123.0-B-2 predictor in lossless mode and leveraging Hybrid Entropy Coder superiority for low-entropy data, present either when near-lossless compression is applied or when lossless compression is used for low-entropy images. The design builds on an implementation on the predictor introduced in~\cite{tsigkanos_2021} operating in lossless mode and the Hybrid Entropy Coder introduced in \cite{chatziantoniou_taes_2022} which provides 1 sample-per-cycle and achieving 285 MSamples/s (4.56 Gbps).

Furthermore, to provide data-rate performance in the range of several Gbps, as required by several next-generation space missions, in this paper we introduce a scalable parallel architecture, exploiting CCSDS-123.0-B-2 segment-level parallelism by partitioning the image along the x-axis of the spectral cube. Partitioning along the x-axis, for the first time to the best of our knowledge to the open literature, does not affect memory footprint, since spectral slice buffering required for the predictor to access the small three-dimensional neighborhood, is partitioned among the different parallel cores. We remark that compression performance for x- axis partitioning is nearly identical and for some images better when compared to y- axis partitioning ~\cite{ccsds123_green_book} while custom weight initialization does not improve performance for large segments.

\begin{figure}[ht]
    \centering
    \includegraphics[width=0.99\linewidth]{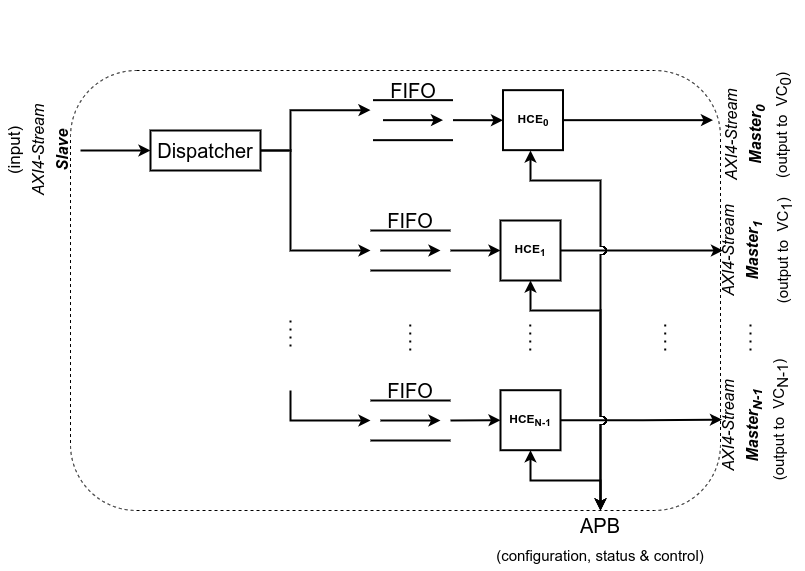}
    \caption{Top-level block diagram of the near-lossless Hyperspectral Compression Engine (HCE) based in CCSDS-123.0-B-2}
    \label{fig:ccsds123b2_parallel_top}
\end{figure}

The introduced scalable, parallel architecture is described in portable VHDL and it is implemented, validated and demonstrated in-house on a commercially available Xilinx KCU105 development board hosting a Xilinx Kintex Ultrascale XCKU040 FPGA using state-of-the-art SpaceFibre serial link interface IP Cores and test equipment (STAR-Ultra PCIe board), provided by STAR Dundee in the framework of the H2020 Hi-SIDE project (https://www.hi-side.space/). An external RMAP memory map communicating via APB is used for configuring the cores with user-defined run-time configuration parameters, as well as controlling them and reading their status. Image data are received from an AXI4-Stream Slave interface, corresponding to a single SpaceFibre virtual channel, and distributed among the compression cores with the use of a dispatcher module. The cores operating in parallel produce compressed data codewords that are transmitted by individual AXI4-Stream Master Interfaces, occupying multiple virtual channels. 
In order to streamline the automatic execution of scripts including SpaceFibre transactions, custom applications were developed, based on the STAR-System API.
The design has also been validated on an AIRBUS D\&S breadboard hosting an XCKU060 device and will be demonstrated as the compressor element of the High-Speed Data Chain (HSDC) system demonstration in the framework of H2020 Hi-SIDE project. Thus, the proposed architecture is directly transferable to the Xilinx Radiation-Tolerant Kintex UltraScale XQRKU060 space-grade devices for space deployments. Finally, the FPGA design is validated against a CCSDS-123.0-B-2 golden reference model provided by CNES, testing exhaustively for all compression parameters in use. 
	
Table~\ref{tab:ccsds123b2_resources} summarizes the resource utilization and performance of our parallel design for 1 and 5 parallel cores for the AVIRIS and AVIRIS-NG instruments configurations. To the best of our knowledge, this is the highest, scalable data-rate performance of near-lossless compression functionality based on CCSDS-123.0-B-2 algorithm implemented in FPGA technology, targeting a space-grade platform for next generation ESA missions.

\section{Channel \& packet-level coding}
\subsection{Bit-level channel coding: encoders for CCSDS-131.0.B-3}
The most challenging operation in LDPC encoding is the multiplication of a bit-vector with a Quasi-Cyclic (QC) matrix. QC matrices are structured matrices, consisting of an array of juxtaposed cyclic sub matrices called circulants. The QC structure is a common feature of all LDPC encoding methods, since the parity check matrices of these codes are QC. Especially for the codes defined in \cite{CCSDS1310b3}, a large number of dense QC matrices is involved in every encoding algorithm and their requirements in terms of hardware implementation resources and complexity cannot be met by LDPC encoders designed for other applications, which also adopt QC LDPC coding.\par
In \cite{Theodoropoulos2020}, we have introduced an architecture to handle this operation based on Linear Feedback Shift Registers (LFSRs). This architecture was applied to all possible LDPC encoding algorithms which can be used for the CCSDS codes of \cite{CCSDS1310b3}, targeting various FPGA platforms. When targeting the KCU105 board, the implementation results are shown in Table \ref{tb:Impl-AR4JA}. Due to the limited resources of the XCKU040 FPGA on the KCU105 board, the ZCU102 board, with a XCZU9EG-2 Zynq UltraScale+ MPSoC has been used for the implementation and validation of the lengthier members of the AR4JA codes. In the special case of the near-earth C2 code, special handling is required to address the additional challenge of the circulants size, which is not a power of two (511 bits). In all cases for all code rates, the LDPC encoding cores have been able to reach a clock frequency of 400 MHz.
	\begin{table}
		\renewcommand{\arraystretch}{1.3}
		\caption{CCSDS-131.0 encoders implementation results}
		\label{tb:Impl-AR4JA}
		\centering
		\begin{tabular}{ccc|cc|c}		
		Rate	&Codeword		&Targeted    &\multicolumn{2}{c|}{Resources} &Throughput	\\
				&length (bits)	&Board      &LUTs	&Flip-Flops				&(Gbps) \\
	
		\hline
		\hline
						1/2		&2048	&\multirow{3}{*}{KCU105}	&2136	&3114 &\multirow{3}{*}{16}	\\
						2/3		&3072	&	&2024 	&1583  &	\\
						4/5		&1280	&	&1644	&1335   &	\\
		\hline			
			        	1/2		&8192   &\multirow{3}{*}{KCU105}		&8428 	&12418&\multirow{3}{*}{12}	\\
		        		2/3		&6144	&	&7119 	&6212 &	\\
						4/5		&5120	&	&5805	&5160 &	\\
		\hline			
						1/2	&32768	&\multirow{3}{*}{ZCU102}	&37682	&49190&\multirow{3}{*}{10}	\\
						2/3		&24576	&	&28292 	&25380&	\\
						4/5		&30480	&	&23459	&20940&	\\
		\hline
		               7/8  &8160   &KCU105 &2793   &1790&6.5\\\hline

		\end{tabular}
	\end{table}

\subsection{Packet-level coding: encoders for CCSDS-131.5}
In the case of packet-level coding, each information symbol to be encoded spans thousands of bits and each complete codeword consists also of many thousands of symbols. Thus, traditional encoding approaches followed by conventional bit-level LDPC encoding are not feasible. An external mass memory subsystem is required to store information and parity symbols in this case and the main implementation challenge for packet-level encoders (and decoders) is the efficient access pattern of the memory. In \cite{Theodoropoulos2022}, we have introduced efficient packet-level encoding algorithms, as well as the hardware accelerators that implement the respective architectures.\par
The information symbols access pattern defines two algorithms for parity symbols calculations, which are described in \cite{Theodoropoulos2022}: the variable node oriented (VNO) and the check node oriented (CNO) algorithms. The complexity of both algorithms is linear to the symbol block length $L$. The main difference between the two algorithms is the order by which parity symbols are being calculated: in the CNO architecture, parity symbols are produced sequentially (one-by-one), by combining a subset of information symbols which have been stored in the mass memory subsystem. On the contrary, in the VNO architecture, information symbols are being processed sequentially: each one updates a subset of parity symbols which is defined by the parity-check matrix of the code. No information symbols are stored in this case and the calculation of all the parity symbols takes place practically at the same time. The two approaches lead to different trade offs of hardware resources, power consumption and throughput performance. Multiple encoding cores can be instantiated to process data in parallel. The accelerators include AXI4-Stream interfaces for input and output of data and AXI4-Lite interfaces for configuration and status control. Mass memory is accessed through AXI4 interfaces. The single-core utilisation and performance data are provided in Table \ref{tb:impl.results}.
\begin{table}
	\renewcommand{\arraystretch}{1.3}
	\caption{CCSDS-131.5 encoders implementation results on KCU105}
	\label{tb:impl.results}
	\centering
	\begin{tabular}{l|c|c}
    &VNO        &CNO\\
	\hline\hline	
	LUTs  &5377     &2031 \\
	\hline
	Flip-Flops  &5714     &3560 \\
	\hline
	36Kbit BRAMs  &24,5     &17 \\
    \hline
	External RAM  &64 MiB    &128 MiB \\
	\hline
	Throughput          &13,3 Gbps  &15,05 Gbps\\
	\hline
	\hline
	\multicolumn{3}{l}{Bus width=512-bits, Symbol length=4KiB}								
	\end{tabular}
\end{table}

\section{Conclusion}\label{Conclusion}
In this special session paper, we provided an overview of state-of-the-art in data-rate performance on-board data processing FPGA-based hardware accelerators developed in the NKUA Digital Systems and Computer Architecture Laboratory (DSCAL), applicable to next-generation remote-sensing and telecommunication applications, including CCSDS hyperspectral image compression and channel-coding at bit-level and packet-level. The DSCAL vision is to: (a) create an IP core portfolio of state-of-the-art on-board data handling algorithms implemented in space-grade and COTS FPGAs in accordance to CCSDS recommended standards, and (b) provide the European space supply chain with products \& services as Center of Excellence in On-Board Data Systems design.


\bibliographystyle{IEEEtran}
\bibliography{libraryAbbr.bib}{}
\end{document}